\documentclass[aps,pre,amsmath,amssymb,reprint]{revtex4-2}

\usepackage[utf8]{inputenc}
\usepackage[T1]{fontenc}
\usepackage[english]{babel}
\usepackage{graphicx}
\usepackage{bm}
\usepackage{xcolor}
\usepackage[normalem]{ulem}
\usepackage[hidelinks]{hyperref}

\renewcommand{\selectlanguage}[1]{}

\renewcommand*{\vec}[1]{\mathbf{#1}}
\newcommand{\mat}[1]{\mathbf{#1}}
\newcommand{\dd}{\mathrm{d}}
\newcommand{\diff}[1]{\mathrm{d}#1\,}
\newcommand{\kB}{{k_\mathrm{B}}}
\newcommand{\rmexc}{{\rm exc}}
\newcommand{\rmext}{{\rm ext}}
\newcommand{\rmint}{{\rm int}}
\newcommand{\rmid}{{\rm id}}
\newcommand{\rmeq}{{\rm eq}}
\newcommand{\rmFMT}{{\rm FMT}}
\DeclareMathOperator{\cov}{cov}

\begin{document}

\title{Automatic differentiation in classical density functional theory:\\Techniques, tools, and tricks of the trade}

\author{Florian Sammüller}
\email{florian.sammueller@uni-bayreuth.de}
\affiliation{Theoretische Physik II, Physikalisches Institut, Universität Bayreuth, D-95447 Bayreuth, Germany}

\date{\today}

\begin{abstract}
We give a unified account of automatic differentiation techniques in the context of classical density functional theory and show how its variational structure ties in naturally with modern differentiable programming paradigms.
Aside from the machine learning of neural density functionals, we argue in favor of utilizing automatic differentiation as a generic framework for the efficient and accurate evaluation of functional and parametric derivatives relevant in a range of common numerical workflows.
Using both neural and analytical density functionals, automatic differentiation yields immediate access to direct correlation functions for investigating structural properties in spatially homogeneous and inhomogeneous systems, with reverse-mode differentiation constituting a general approach for free-energy-based functionals.
Forward-mode automatic differentiation facilitates bespoke treatment of fundamental measure theory, and it is a natural choice for evaluating directional functional (Gateaux) derivatives, which encapsulate the structure of Ornstein-Zernike equations as well as specific sum rules arising from statistical mechanical gauge invariance.
Higher-order direct correlation functionals are accessible via nested automatic differentiation.
The Euler-Lagrange equation constitutes a fixed-point condition for the equilibrium density profile, which is amenable to implicit differentiation approaches that provide immediate access to total correlation functions and local fluctuation profiles.
We lay out theoretical background, concrete tools, and practical guidelines for implementations.
Pertinent techniques are demonstrated in a supplemental programming tutorial.
\end{abstract}

\maketitle

\section{Introduction}

From a practitioner's perspective, classical density functional theory \cite{Evans1979NatureLiquidvapourInterface,Evans1992DensityFunctionalsTheory,Hansen2013TheorySimpleLiquids} lends itself well to the utilization of computational approaches.
While purely analytical investigations remain feasible in specific setups, such as substantial recent progress in mapping out wetting phase diagrams of square-gradient models \cite{Indekeu2022WettingNonwettingTricritical,Parry2024WettingAlgebraicCurves,Parry2026ExactSolutionKoga}, working with more elaborate functionals in general applications usually requires resorting to numerical treatment.
The classical density functional formalism thereby provides a clear-cut blueprint for predicting both structural and thermodynamic properties of a considered many-particle system, as is relevant to address a wide array of physical phenomena in fluids and soft matter.

For a particular fluid model under consideration, as characterized by its (microscopic) interparticle interactions, the excess free energy functional $F_\rmexc[\rho]$ constitutes the central generator of the nontrivial contribution to the free energy along with the hierarchy of direct correlation functions.
Classical density functional theory ascertains that $F_\rmexc[\rho]$ is a universal functional of the density profile $\rho(\vec{r})$, where~$\vec{r}$ denotes generic position and where functional dependence is indicated by square brackets.
The merits of the classical density functional approach are hence both its excellent computational performance, as no explicit many-body description is invoked, as well as the thermodynamic consistency due to the unique free energy starting point.

When working on the basis of analytical density functionals, \emph{derive-then-code} approaches are common in practice, whereby a symbolic (e.g.\ pen-and-paper) calculation of functional derivatives of $F_\rmexc[\rho]$ precedes conventionally their numerical implementation.
While such treatment is entirely manageable and also insightful for certain model functionals, e.g.\ Percus' iconic result for the hard rod fluid \cite{Percus1976EquilibriumStateClassical}, more elaborate functionals, such as fundamental measure descriptions of hard sphere fluids \cite{Rosenfeld1989FreeenergyModelInhomogeneous,Kierlik1990FreeenergyDensityFunctional,Phan1993EquivalenceTwoFreeenergy,Roth2002FundamentalMeasureTheory,Hansen-Goos2006DensityFunctionalTheory,Roth2010FundamentalMeasureTheory}, can possess intricate analytical forms, making symbolic differentiation as well as the corresponding numerical implementation cumbersome and error-prone.
Computer algebra systems can of course alleviate these issues to a certain extent, but results may still suffer from expression swell \cite{Griewank2008EvaluatingDerivativesPrinciples} commonly encountered in purely symbolic treatments.

Utilizing alternatives to symbolic differentiation becomes mandatory when working on the basis of neural density functionals \cite{Sammuller2023NeuralFunctionalTheory,Sammuller2024WhyNeuralFunctionals,Sammuller2025NeuralDensityFunctional,Sammuller2026DeterminingChemicalPotential}.
These constitute highly accurate representations of pertinent functional mappings in terms of neural networks, which are machine-learned on the grounds of simulation data, thus overcoming the limited availability of analytical density functionals.
Recent applications of neural density functional theory address increasingly complex fluid models ranging from multicomponent \cite{Robitschko2025LearningBulkInterfacial,Zhou2026RolesBulkSurface}, anisotropic \cite{Simon2024MachineLearningDensity,Yang2025HighdimensionalOperatorLearning}, and ionic systems \cite{Bui2025FirstprinciplesApproachElectromechanics,Bui2025LearningClassicalDensity,Bui2026DielectrocapillarityExquisiteControl,Bui2026MolecularStructureBreaks,Cheng2026EquivariantClassicalDensity} to ab initio descriptions of water and carbon dioxide \cite{Bui2026UnifiedMachinelearningFramework,Bui2026CharacterizingAdsorptionThermodynamics}.
Extensions of the method tackle the development of regularization schemes \cite{Dijkman2025LearningNeuralFreeenergy,Sammuller2024NeuralDensityFunctionals,Kampa2026MetadensityFunctionalLearning}, the generalization across varying interparticle interaction potentials \cite{Kampa2025MetadensityFunctionalTheory,Kampa2026MetadensityFunctionalLearning,Kampa2026SphericalMetadensityFunctional}, the prediction of complex order parameters \cite{Sammuller2024HyperdensityFunctionalTheory,Sammuller2025WhyHyperdensityFunctionals,Sammuller2026MultivariateHyperdensityFunctional}, as well as geometrical enhancements to deal with orientational \cite{Simon2024MachineLearningDensity,Yang2025HighdimensionalOperatorLearning}, spherical \cite{Kampa2026SphericalMetadensityFunctional}, two-dimensional \cite{Glitsch2025NeuralDensityFunctional}, and three-dimensional \cite{Weimar2026CubicequivariantNeuralDensity,Cheng2026EquivariantClassicalDensity,Cheng2026EquivariantLearningTransferable,Bui2026CharacterizingAdsorptionThermodynamics} resolution.

Automatic differentiation \cite{Griewank2008EvaluatingDerivativesPrinciples,Margossian2019ReviewAutomaticDifferentiation,Baydin2018AutomaticDifferentiationMachine,Griewank2012WhoInventedReverse} can provide an efficient alternative to symbolic differentiation.
The method is an integral part in the training of neural functionals as well as central in a wide range of more general machine-learning applications, where a loss function measures the discrepancy of neural network predictions to (prescribed) targets.
Automatic differentiation is used to determine the gradient of this loss function with respect to the usually large number of trainable neural network parameters in order to enable their gradient-based optimization; this mechanism is commonly referred to as \emph{backpropagation}.
However, automatic differentiation techniques are highly useful far beyond machine-learning applications and their generic utilization constitutes a key principle of differentiable programming, which underlies an increasing range of modern scientific computing workflows.

Despite this significant potential and the surge of ready-to-use programming frameworks, automatic differentiation remains arguably underutilized in certain disciplines, not least as a consequence of both conceptual and technical subtleties.
What might be surprising and in clear distinction to more conventional differentiation methods, such as symbolic differentiation and numerical finite differencing, is the fact that a choice between two different modes is inherent to (first-order) automatic differentiation, cf.\ Refs.~\cite{Griewank2008EvaluatingDerivativesPrinciples,Margossian2019ReviewAutomaticDifferentiation,Baydin2018AutomaticDifferentiationMachine} for detailed reviews and Ref.~\cite{,Griewank2012WhoInventedReverse} for a historical account.
While both forward- and reverse-mode differentiation are entirely capable of delivering any (well-defined) derivative in principle, it is decisive to be aware of practical and conceptual implications for their effective use in applications.
As we lay out in this work, identifying the most suitable automatic differentiation variant is particularly relevant when working with classical density functionals.
These constitute high-dimensional mappings in numerical applications, whereby the targeted utilization of appropriate automatic differentiation schemes can curb computational limitations of conventional approaches, as we demonstrate.

Using automatic differentiation methods in existing numerical programs requires dedicated consideration, as various distinct (and sometimes mutually exclusive) strategies exist.
Dual numbers are an effective means to realize forward-mode differentiation solely by using their arithmetic properties; hyperdual numbers generalize this concept to multiple derivative components and higher-order derivatives.
\citet{Rehner2021ApplicationGeneralizedHyper} put this technique to use in their equation of state and classical density functional framework FeOs \cite{Rehner2023FeOsOpenSourceFramework}.
In general, however, incorporating (hyper\nobreakdash-)dual numbers for forward-mode differentiation in existing programs may be challenging, e.g.\ due to strict typing systems or calls to external libraries, as all relevant parts of the program must be accommodated to deal with this new number type.
We lay out flexible alternatives for the numerical treatment of classical density functionals via forward-mode differentiation in this work.

Reverse-mode differentiation is the counterpart to forward-mode differentiation and it is arguably key to unlocking the full prowess of automatic differentiation schemes.
Its mechanism is more involved and generally requires some form of introspection into the control flow of a program, which may again pose practical obstacles for seamless incorporation into existing code.
Recent developments of classical density functional programs in selected automatic differentiation frameworks have shown the merit of making reverse-mode differentiation available in specific practical applications \cite{Sammuller2024NeuralDensityFunctionals,Dijkman2025LearningNeuralFreeenergy,Teh2025ClassicalDensityFunctional,Thiele2025UnlockingHydrogensPotential,Thiele2026EfficientPredictionMulticomponent}.
We lay out in this work practical guidelines and concrete examples for the \emph{generic} utilization of automatic differentiation techniques in classical density functional calculations, thus providing a template for the effective incorporation of modern scientific computing and differentiable programming approaches.
Pertinent techniques are demonstrated in a programming tutorial, which supplements this work and which is openly available \cite{Tutorial}.

This work is structured as follows.
We give an overview of fundamentals in Sec.~\ref{sec:fundamentals}, which encompasses general accounts of classical density functional theory (Sec.~\ref{sec:DFT}) and automatic differentiation (Sec.~\ref{sec:automatic_differentiation}).
In Sec.~\ref{sec:applications}, we turn to applications and describe in Sec.~\ref{sec:model_functionals} the analytical and neural model functionals based on which we exemplify numerical workflows.
The computation of (higher-order) direct correlation functions via automatic differentiation is laid out in Sec.~\ref{sec:direct_correlation_functions}, whereby techniques specific to fundamental measure theory as well as generically applicable schemes are presented.
We reformulate Ornstein-Zernike equations and sum rules in terms of directional functional (Gateaux) derivatives in Sec.~\ref{sec:OZ_Gateaux} and lay out consequences for their effective numerical treatment.
Implicit differentiation schemes are introduced in Sec.~\ref{sec:implicit_differentiation} alongside their application to self-consistency relations in classical density functional calculations.
Conclusions are given in Sec.~\ref{sec:conclusions}.

\section{Fundamentals}
\label{sec:fundamentals}

\subsection{Classical density functional theory}
\label{sec:DFT}

In classical density functional theory \cite{Evans1979NatureLiquidvapourInterface,Evans1992DensityFunctionalsTheory,Hansen2013TheorySimpleLiquids}, the functional minimization principle
\begin{equation}
    \label{eq:DFT_minimization}
    \left.\frac{\delta \Omega[\rho]}{\delta \rho(\vec{r})}\right|_{\rho_\rmeq} = 0 \quad \mathrm{(min)}
\end{equation}
of the grand potential $\Omega[\rho]$ constitutes the central condition for determining the equilibrium density profile $\rho_\rmeq(\vec{r})$ of a classical many-particle system subject to an inhomogeneous environment.
The grand potential $\Omega[\rho]$ is thereby expressed as a functional of the density profile $\rho(\vec{r})$, as indicated by the square brackets, and it can be decomposed as follows:
\begin{equation}
    \label{eq:Omega_splitting}
    \Omega[\rho] = F_\rmid[\rho] + F_\rmexc[\rho] + \int \diff{\vec{r}} \rho(\vec{r}) [V_\rmext(\vec{r}) - \mu].
\end{equation}
The intrinsic ideal-gas free energy is $F_\rmid[\rho] = \kB T \int \diff{\vec{r}} \rho(\vec{r}) [\ln(\rho(\vec{r}) \Lambda^d) - 1]$ with the Boltzmann constant $\kB$, temperature $T$, de Broglie wavelength $\Lambda$, and spatial dimensionality $d$.
In Eq.~\eqref{eq:Omega_splitting}, the last term accounts for the contribution due to an external potential $V_\rmext(\vec{r})$ and chemical potential $\mu$.
The excess free energy functional $F_\rmexc[\rho]$ is unknown in general and describes universally the effects of interparticle interactions for a fluid model under consideration, as determined by its intrinsic Hamiltonian.
Both $F_\rmid[\rho]$ and $F_\rmexc[\rho]$ possess generally parametric dependence on the temperature $T$, which we suppress in our notation for brevity.
Evaluating $\Omega[\rho]$ at the equilibrium density profile $\rho_\rmeq(\vec{r})$ as determined by the minimization condition~\eqref{eq:DFT_minimization} yields the corresponding value of the grand potential.
In the following, we drop the subscript $\rmeq$ and set the thermal de Broglie wavelength $\Lambda$ to unity.

Inserting the grand potential decomposition~\eqref{eq:Omega_splitting} into Eq.~\eqref{eq:DFT_minimization} and carrying out the functional density derivative $\delta / \delta \rho(\vec{r})$ yields the Euler-Lagrange equation
\begin{equation}
    \label{eq:Euler-Lagrange}
    \rho(\vec{r}) = \exp\left[ -\beta (V_\rmext(\vec{r}) - \mu) + c_1(\vec{r}; [\rho]) \right],
\end{equation}
where $\beta = 1 / (\kB T)$.
Equation~\eqref{eq:Euler-Lagrange} determines the density profile $\rho(\vec{r})$ self-consistently in terms of a fixed-point condition, which can be solved efficiently with standard iteration techniques.
A simple yet effective scheme is mixed Picard iteration, whereby the density profile is refined until convergence according to the iteration protocol
\begin{equation}
    \label{eq:Picard}
    \rho(\vec{r}) \leftarrow \alpha R(\vec{r}; [\rho, V_\rmext], \mu, T) + (1 - \alpha) \rho(\vec{r}).
\end{equation}
The right-hand side of Eq.~\eqref{eq:Euler-Lagrange} is denoted by $R(\vec{r}; [\rho, V_\rmext], \mu, T)$ and it is evaluated in Eq.~\eqref{eq:Picard} for the given control parameters and with the density profile of the current iteration; $0 < \alpha < 1$ is a scalar mixing parameter aiding numerical stability.
The one-body direct correlation functional
\begin{equation}
    \label{eq:c1_from_Fexc}
    c_1(\vec{r}; [\rho]) = - \beta \frac{\delta F_\rmexc[\rho]}{\delta \rho(\vec{r})}
\end{equation}
constitutes the sole nontrivial contribution.
It captures all effects of interparticle interactions on the one-body level and it follows formally from functional differentiation of $F_\rmexc[\rho]$ with respect to $\rho(\vec{r})$, as made explicit in Eq.~\eqref{eq:c1_from_Fexc}.

Applying subsequent functional density derivatives to $F_\rmexc[\rho]$ generates a hierarchy of direct correlation functionals, with the two-body direct correlation functional
\begin{equation}
    \label{eq:c2_from_c1}
    c_2(\vec{r}, \vec{r}'; [\rho]) = \frac{\delta c_1(\vec{r}; [\rho])}{\delta \rho(\vec{r}')}
\end{equation}
being paramount for describing pair correlation effects.
The inhomogeneous Ornstein-Zernike equation \cite{Hansen2013TheorySimpleLiquids}
\begin{equation}
    \label{eq:OZ}
    h(\vec{r}, \vec{r}') = c_2(\vec{r}, \vec{r}') + \int \diff{\vec{r}''} c_2(\vec{r}, \vec{r}'') \rho(\vec{r}'') h(\vec{r}'', \vec{r}')
\end{equation}
features $c_2(\vec{r}, \vec{r}')$ and determines its relation to the total pair correlation function $h(\vec{r}, \vec{r}') = \langle \hat{\rho}(\vec{r}) \hat{\rho}(\vec{r}') \rangle / (\rho(\vec{r}) \rho(\vec{r}')) - \delta(\vec{r} - \vec{r}') / \rho(\vec{r}) - 1$ in the form of a closed integral equation.
The angular brackets thereby denote the equilibrium average and $\hat{\rho}(\vec{r})$ is the density operator.
The derivation of Eq.~\eqref{eq:OZ} can be based on functional differentiation of the Euler-Lagrange equation~\eqref{eq:Euler-Lagrange} with respect to $V_\rmext(\vec{r})$.
Identification of the density-density correlation function $H_2(\vec{r}, \vec{r}') = - \delta \rho(\vec{r}) / \delta \beta V_\rmext(\vec{r}') = \langle \hat{\rho}(\vec{r}) \hat{\rho}(\vec{r}') \rangle - \rho(\vec{r}) \rho(\vec{r}')$ and rearrangement leads to the well-known form~\eqref{eq:OZ}.

The formal structure laid out above makes evident that functional differentiation is a key mechanism for generating insightful and physically relevant quantities and relations within classical density functional theory.
Additionally, partial parametric derivatives arise naturally from the connection to thermodynamics, e.g.\ when considering the differential changes of control parameters such as $T$ or $\mu$.
As shown below, automatic differentiation can serve as a generic toolbox to get to grips with these different kinds of derivatives in numerical work, thus supporting the development of modern computational prediction schemes.
Before presenting concrete workflows and applications in Sec.~\ref{sec:applications}, we give a brief survey of automatic differentiation fundamentals.

\subsection{Automatic differentiation}
\label{sec:automatic_differentiation}

In the following, we focus on the disambiguation of forward- and reverse-mode automatic differentiation as well as on the consequences for classical density functional applications.
We recall Refs.~\cite{Griewank2008EvaluatingDerivativesPrinciples,Margossian2019ReviewAutomaticDifferentiation,Baydin2018AutomaticDifferentiationMachine} for detailed reviews and Ref.~\cite{Griewank2012WhoInventedReverse} for a historical account.

The existence of two distinct differentiation modes can be rationalized based on their mathematical origin in differential geometry.
In a rigorous sense, forward-mode automatic differentiation implements the \emph{pushforward} of a map $f\colon \mathcal{M} \to \mathcal{N}$ between two (general) smooth manifolds $\mathcal{M}$ and $\mathcal{N}$; commonly, and specifically in our numerical settings, $\mathcal{M} = \mathbb{R}^m$ and $\mathcal{N} = \mathbb{R}^n$ with $m, n \in \mathbb{N}$, whereby both $m$ and $n$ can be very large in concrete applications, e.g.\ to represent spatial discretization.
The pushforward constitutes a linear map from tangent vectors of $\mathcal{M}$ to tangent vectors of $\mathcal{N}$ and it hence determines how perturbations of the arguments of $f$ transform into perturbations of its output, in line with the common intuition associated with (directional) derivatives.
Reverse-mode differentiation arises as the dual operation and implements, formally speaking, the \emph{pullback} from cotangent vectors of $\mathcal{N}$ to cotangent vectors of $\mathcal{M}$.
The technique therefore addresses the question how perturbations of the output of $f$ relate back to changes in the input variables, thus amounting to a form of sensitivity analysis.

Forward- and reverse-mode automatic differentiation are made operational by respective primitives, which facilitate to evaluate the pushforward and pullback of arbitrary composite functions iteratively.
The primitive operation of forward-mode differentiation is the Jacobian-vector product, which prescribes the flow of derivatives from the input to the output of any elementary expression, i.e.\ $\mat{J}_f \cdot \vec{v}$ yields the infinitesimal change of $f$ with respect to a perturbation of its input along the vector $\vec{v}$, whereby $\mat{J}_f$ denotes the Jacobian matrix of $f$.
For functions $f = f_p \circ \dots \circ f_2 \circ f_1$ composed of $p$ subexpressions $f_1, f_2, \dots, f_p$, the derivative information can be propagated alongside the primal computation according to the chain rule
\begin{equation}
    \label{eq:forward_mode_composition}
    \mat{J}_f \cdot \vec{v} = \mat{J}_{f_p} \cdot (\dots \cdot (\mat{J}_{f_2} \cdot (\mat{J}_{f_1} \cdot \vec{v}))).
\end{equation}
Importantly, the Jacobians of the subexpressions, $\mat{J}_{f_1}, \mat{J}_{f_2}, \dots, \mat{J}_{f_p}$, need not be materialized by calculating each of their individual matrix elements.
Instead, only the action of a Jacobian on a given vector needs to be determined to compute the repeated matrix-vector products, as indicated in the notation on the right-hand side of Eq.~\eqref{eq:forward_mode_composition}.
If required, the full Jacobian matrix $\mat{J}_f$ can be collected via forward-mode differentiation \emph{one column at a time} by evaluating Eq.~\eqref{eq:forward_mode_composition} with standard basis vectors in place of $\vec{v}$.
This mode is hence especially suited for functions with low-dimensional input space $\mathcal{M}$.
In particular, variations with respect to a single input parameter, as is pertinent in our setting e.g.\ for thermodynamic as well as directional functional derivatives (cf.\ Sec.~\ref{sec:OZ_Gateaux}), call for the utilization of forward-mode differentiation.

Reverse-mode derivatives of a given function $f$ are accordingly realized by vector-Jacobian products $\vec{w}^t \cdot \mat{J}_f$, where the superscript $t$ denotes the transpose and where $\vec{w}$ is of the same dimension as the output of $f$.
The reversed order of the two factors is pertinent:
In contrast to forward-mode differentiation, the evaluation of reverse-mode derivatives of composite functions is more involved, as the chain rule
\begin{equation}
    \label{eq:reverse_mode_composite}
    \vec{w}^t \cdot \mat{J}_f = (((\vec{w}^t \cdot \mat{J}_{f_p}) \cdot \dots) \cdot \mat{J}_{f_2}) \cdot \mat{J}_{f_1}
\end{equation}
implies a \emph{backward} collection of vector-Jacobian products.
Therefore, the function $f$ needs to be traversed in a first primal computation, thereby tracking all subexpressions, before the iterated vector-Jacobian products can be carried out according to Eq.~\eqref{eq:reverse_mode_composite} in a second reverse pass.
Existing reverse-mode differentiation implementations represent the computational graph of to-be-differentiated functions e.g.\ by utilizing sophisticated tracking systems, source code transformations, or compiler toolchains.
Despite this increased overhead, reverse-mode differentiation remains the method of choice for mappings with low-dimensional output, as the full Jacobian $\mat{J}_f$ can be collected \emph{one row at a time} by setting $\vec{w}$ to the standard basis vectors of the output space.
This benefit is exploited heavily in machine learning applications, such as in the training of neural density functionals \cite{Sammuller2023NeuralFunctionalTheory,Sammuller2024WhyNeuralFunctionals,Sammuller2024NeuralDensityFunctionals,Sammuller2025NeuralDensityFunctional,Sammuller2026DeterminingChemicalPotential,Bui2025FirstprinciplesApproachElectromechanics,Bui2025LearningClassicalDensity,Bui2026DielectrocapillarityExquisiteControl,Simon2024MachineLearningDensity,Dijkman2025LearningNeuralFreeenergy,Cheng2026EquivariantLearningTransferable,Weimar2026CubicequivariantNeuralDensity}, for calculating gradients of a scalar loss function with respect to all trainable neural network parameters in a single reverse pass.
From the viewpoint of the classical density functional formalism, reverse-mode differentiation proves equally useful for evaluating functional derivatives, as the input of a functional constitutes a high-dimensional object, whereas its output is usually scalar; the excess free energy functional $F_\rmexc[\rho]$ serves as an instructive and highly relevant example (cf.\ Sec.~\ref{sec:direct_correlation_functions}).

Realizing the calculation of Jacobian-vector and vector-Jacobian products is the central purpose of available automatic differentiation implementations.
As is evident from the different structures of Eqs.~\eqref{eq:forward_mode_composition} and \eqref{eq:reverse_mode_composite}, forward- and reverse-mode differentiation may thereby make use of distinct techniques, although approaches exist to unify both variants \cite{Frostig2021DecomposingReversemodeAutomatic}.

We recall that dual numbers provide a conceptually simple means to implement forward-mode differentiation.
A dual number $a + b \varepsilon$ constitutes of a real part $a \in \mathbb{R}$ and a dual part $b \in \mathbb{R}$; the dual symbol $\varepsilon$ satisfies $\varepsilon^2 = 0$.
For any function $f(x)$ that can be expressed in terms of fundamental arithmetic operations, its evaluation using dual number arithmetic, i.e.\ $f(a + b\varepsilon)$, yields both the primal output value as well as the derivative upon setting $a$ to the desired primal input value and $b = 1$.
Hyperdual numbers are a generalization to facilitate multivariate as well as higher-order differentiation and they have been proven useful in the context of classical density functional theory and for thermodynamic calculations \cite{Rehner2021ApplicationGeneralizedHyper,Rehner2023FeOsOpenSourceFramework}.

A common practice for implementing reverse-mode differentiation is to first choose an automatic differentiation library, and to express all calculations within its closed ecosystem in order to facilitate differentiability.
This is due to the increased difficulty of reverse-mode differentiation, which requires some form of reflection, i.e.\ the ability to store and inspect the computational graph of a function one aims to differentiate, in order to be able to carry out the reverse pass; we recall the order of operations in Eq.~\eqref{eq:reverse_mode_composite}.
State-of-the-art software packages, particularly well-known machine-learning frameworks, provide both the required tracking methods as well as a wide catalogue of numerical operations along with their respective differentiation rules, i.e.\ Jacobian-vector and vector-Jacobian products, oftentimes also allowing users to add or override these rules where required.
More generic approaches aim for increased interoperability and extensibility by providing differentiable implementations of base programming language features; Julia \cite{Bezanson2017JuliaFreshApproach} constitutes a noteworthy example.
Separating the implementation of automatic differentiation from any high-level programming language via the utilization of compiler toolchains is a further recent development that pursues generic differentiability.
The library Enzyme \cite{Moses2020InsteadRewritingForeign} rests on such compiler techniques, which carry out automatic differentiation on an intermediate compiled version of a program.

For our numerical examples in Sec.~\ref{sec:applications}, we utilize Julia \cite{Bezanson2017JuliaFreshApproach} in tandem with Enzyme \cite{Moses2020InsteadRewritingForeign}, which implements both forward- and reverse-mode automatic differentiation based on compiler techniques.

\section{Applications}
\label{sec:applications}

\subsection{Analytical and neural density functionals}
\label{sec:model_functionals}

\subsubsection{Fundamental measure theory and Percus' functional for the hard rod fluid}

Fundamental measure theory constitutes the arguably most prominent class of analytical classical density functionals, which facilitate the accurate description of fluids with hard-core repulsion, cf.\ Ref.~\cite{Roth2010FundamentalMeasureTheory} for a review.
Common to all fundamental measure functionals is the following form of the excess free energy functional:
\begin{equation}
    \label{eq:Fexc_FMT}
    \beta F_\rmexc^\rmFMT[\rho] = \int \diff{\vec{r}} \Phi(\{n_\alpha(\vec{r}\}),
\end{equation}
where $\{n_\alpha(\vec{r})\}$ denotes the set of weighted densities.
Each $n_\alpha(\vec{r}) = (\omega_\alpha \star \rho)(\vec{r})$ is obtained by convolution of the density profile with a corresponding weight function $\omega_\alpha(\vec{r})$, which encodes geometrical features of the underlying hard-particle fluid model.
The index $\alpha$ thereby enumerates all weight functions, which may in general be scalar \cite{Kierlik1990FreeenergyDensityFunctional,Phan1993EquivalenceTwoFreeenergy}, vectorial \cite{Rosenfeld1989FreeenergyModelInhomogeneous}, or tensorial \cite{Tarazona2000DensityFunctionalHard}.
We denote the convolution of two functions $f(\vec{r})$ and $g(\vec{r})$ by $(f \star g)(\vec{r})$.
The choice of weight functions along with the algebraic structure of $\Phi(\{n_\alpha\})$ is central in fundamental measure theory, with the White Bear functionals \cite{Roth2002FundamentalMeasureTheory,Hansen-Goos2006DensityFunctionalTheory} constituting arguably the state-of-the-art analytical benchmark for the hard sphere fluid.

Inserting the general fundamental measure expression~\eqref{eq:Fexc_FMT} into Eq.~\eqref{eq:c1_from_Fexc} and carrying out the functional derivative yields
\begin{equation}
    \label{eq:c1_FMT}
    c_1^\rmFMT(\vec{r}; [\rho]) = - \sum_\alpha \left( \omega_\alpha \star \frac{\partial \Phi}{\partial n_\alpha} \right)(\vec{r}),
\end{equation}
thus continuing the convolutional structure.
While the term $\partial \Phi / \partial n_\alpha$ on the right-hand side of Eq.~\eqref{eq:c1_FMT} does carry density functional dependence, one should note that it is not a functional derivative: only partial (parametric) derivatives of $\Phi(\{n_\alpha\})$ with respect to each weighted density $n_\alpha$ need to be determined.
The resulting derivatives are then evaluated for a given density profile $\rho(\vec{r})$ before entering the convolutions in Eq.~\eqref{eq:c1_FMT}.

Contrary to the hard sphere fluid, where fundamental measure theory remains approximate, Percus' functional \cite{Percus1976EquilibriumStateClassical} permits exact treatment of hard rods with diameter $\sigma$ in one dimension ($\vec{r} = x$).
Its analytical excess free energy can be cast into fundamental measure form \cite{Sammuller2024WhyNeuralFunctionals}, whereby the pertinent weight functions are
\begin{align}
    \label{eq:Percus_omega_0}
    \omega_0(x) &= \frac{1}{2} \left[\delta\left(x - \frac{\sigma}{2}\right) + \delta\left(x + \frac{\sigma}{2}\right)\right],\\
    \label{eq:Percus_omega_1}
    \omega_1(x) &= \Theta\left(\frac{\sigma}{2} - |x|\right),
\end{align}
and the excess free energy integrand of Eq.~\eqref{eq:Fexc_FMT} is given as
\begin{equation}
    \label{eq:Percus_Phi}
    \Phi(n_0, n_1) = - n_0 \ln(1 - n_1).
\end{equation}
We utilize this simple yet instructive analytical functional to illustrate automatic differentiation techniques presented in subsequent sections.
In particular, the fundamental measure structure itself suggests the utilization of automatic partial derivatives in Eq.~\eqref{eq:c1_FMT}.
We lay out suitable forward-mode differentiation methods in Sec.~\ref{sec:direct_correlation_functions_FMT}.

\subsubsection{Neural functionals}

Besides Percus' analytical density functional, we additionally consider a readily available \cite{Sammuller2024WhyNeuralFunctionals} neural functional for the hard rod fluid to exemplify our methods.
The one-body direct correlation functional $c_1(\vec{r}; [\rho])$ is thereby represented in terms of a simple neural network that has been machine-learned based on 512 grand canonical Monte Carlo simulation results of the hard rod fluid in randomized inhomogeneous environments \cite{Sammuller2023NeuralFunctionalTheory,Sammuller2024WhyNeuralFunctionals}.
The discrepancy of neural functional predictions to the ground-truth data has been measured in terms of a standard mean-squared-error loss function, based on which the optimization of the neural network parameters proceeded via the gradient-based Adam optimization routine.
Reverse-mode automatic differentiation thereby constitutes the underlying mechanism for gaining access to partial derivatives of the loss function with respect to all trainable neural network parameters.
We recall detailed accounts and extensions of neural density functional theory given in Refs.~\cite{Sammuller2023NeuralFunctionalTheory,Sammuller2024WhyNeuralFunctionals,Sammuller2024NeuralDensityFunctionals,Sammuller2025NeuralDensityFunctional} as well as the possibility to determine simultaneously unknown chemical potentials across a range of inhomogeneous systems \cite{Sammuller2026DeterminingChemicalPotential}.

Instead of representing $c_1(\vec{r}; [\rho])$ directly, it is also possible to consider $F_\rmexc[\rho]$ as the neural network output \cite{Dijkman2025LearningNeuralFreeenergy,Sammuller2024NeuralDensityFunctionals} and to obtain $c_1(\vec{r}; [\rho])$ via reverse-mode automatic differentiation, cf.\ Sec.~\ref{sec:direct_correlation_functions_generic}.
While representing $F_\rmexc[\rho]$ directly may initially purport certain benefits, we recall that the excess free energy can be obtained from functional line integration of $c_1(\vec{r}; [\rho])$ \cite{Evans1992DensityFunctionalsTheory,Sammuller2023NeuralFunctionalTheory,Sammuller2024WhyNeuralFunctionals}, parameterized e.g.\ via
\begin{equation}
    \label{eq:Fexc_functional_line_integral}
    F_\rmexc[\rho] = - \kB T \int \diff{\vec{r}} \rho(\vec{r}) \int_0^1 \diff{a} c_1(\vec{r}; [\rho_a]),
\end{equation}
where $\rho_a(\vec{r}) = a \rho(\vec{r})$, $0 \leq a \leq 1$.
Neural functionals representing $c_1(\vec{r}; [\rho])$ have been demonstrated to achieve high thermodynamic consistency when used in such settings \cite{Sammuller2023NeuralFunctionalTheory,Sammuller2024NeuralDensityFunctionals,Sammuller2025NeuralDensityFunctional,Sammuller2026DeterminingChemicalPotential}.

\subsection{Direct correlation functions}
\label{sec:direct_correlation_functions}

\begin{figure}[tb]
    \centering
    \includegraphics{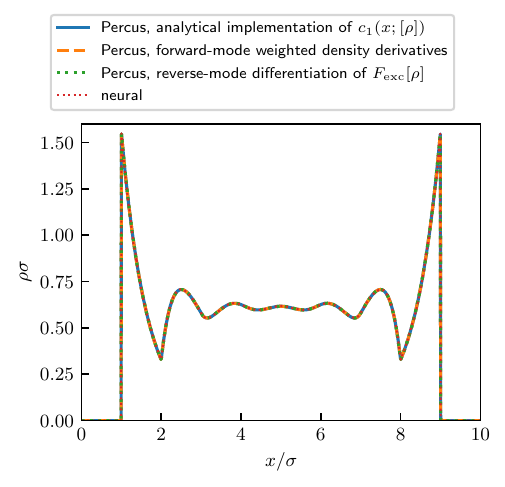}
    \caption{
    Equilibrium density profiles $\rho(x)$ of the hard rod fluid in confinement between two hard walls at $x / \sigma = 1$ and $x / \sigma = 9$ for scaled chemical potential $\beta \mu = 2$.
    We compare results obtained via self-consistent solution of the Euler-Lagrange equation~\eqref{eq:Euler-Lagrange} with mixed Picard iteration~\eqref{eq:Picard} using several different implementations of the one-body direct correlation functional $c_1(x; [\rho])$, as indicated:
    analytical implementation of $c_1(x; [\rho])$ according to Eqs.~\eqref{eq:c1_FMT}--\eqref{eq:Percus_Phi} (solid blue line), evaluation of weighted density derivatives in Eq.~\eqref{eq:c1_FMT} via forward-mode automatic differentiation (dashed orange line), reverse-mode differentiation of $F_\mathrm{exc}[\rho]$ as given via Eqs.~\eqref{eq:Fexc_FMT} and \eqref{eq:Percus_Phi} (dotted green line), and a neural functional representing $c_1(x; [\rho])$ of the hard rod fluid (dotted red line).
    All results agree with each other.
    }
    \label{fig:rhos}
\end{figure}

\subsubsection{Automatic weighted density derivatives in fundamental measure theory}
\label{sec:direct_correlation_functions_FMT}

The fundamental measure form~\eqref{eq:c1_FMT} of the direct correlation functional permits efficient treatment of the weighted density derivatives $\partial \Phi(\{n_\alpha\}) / \partial n_\alpha$ via forward-mode automatic differentiation.
While \citet{Rehner2023FeOsOpenSourceFramework} use hyperdual numbers to facilitate this task in their library FeOs, the concept applies irrespective of the concrete implementation of forward-mode differentiation.
The approach rests on the fact that $\Phi(\{n_\alpha\})$ constitutes a mere algebraic function of all weighted densities $\{n_\alpha\}$, mapping at each position $\vec{r}$ a set of scalar inputs to a scalar output.
A single forward-mode differentiation pass suffices to compute the entire \emph{profile} $\Phi(\{n_\alpha(\vec{r})\})$ along with the weighted density derivative $\partial \Phi(\{n_\alpha(\vec{r})\}) / \partial n_\alpha(\vec{r})$ for one given index $\alpha$ at all (discretized) positions $\vec{r}$ of the system domain.
For each weighted density $n_\alpha$, one forward-mode differentiation hence needs to be carried out to obtain the corresponding weighted density derivative $\partial \Phi(\{n_\alpha\}) / \partial n_\alpha$; the total number of forward-mode differentiation passes is therefore determined by the number of (linearly independent) weight functions.
The utilization of automatic differentiation circumvents any need for symbolic calculation and implementation of weighted density derivatives, which is particularly beneficial for advanced functionals \cite{Rosenfeld1989FreeenergyModelInhomogeneous,Kierlik1990FreeenergyDensityFunctional,Phan1993EquivalenceTwoFreeenergy,Roth2002FundamentalMeasureTheory,Hansen-Goos2006DensityFunctionalTheory,Roth2010FundamentalMeasureTheory}.
Practitioners only need to supply the form of $\Phi(\{n_\alpha\})$ alongside the set of weight functions; all derivatives $\partial \Phi(\{n_\alpha\}) / \partial n_\alpha$, and hence also the one-body direct correlation function~\eqref{eq:c1_FMT} essential in the Euler-Lagrange equation~\eqref{eq:Euler-Lagrange}, follow without any additional effort.
The approach is exemplified in Fig.~\ref{fig:rhos} on the basis of Percus' functional for the hard rod fluid \cite{Percus1976EquilibriumStateClassical}, where an explicit implementation of $c_1(x; [\rho])$ according to the analytical expressions~\eqref{eq:c1_FMT}--\eqref{eq:Percus_Phi} is compared with automatic forward-mode weighted density derivatives for the immediate evaluation of Eq.~\eqref{eq:c1_FMT}.

Second-order weighted density derivatives become pertinent in the two-body direct correlation functional in fundamental measure form \cite{Sammuller2024WhyNeuralFunctionals}:
\begin{equation}
    \label{eq:c2_FMT}
    \begin{split}
    &c_2^\rmFMT(\vec{r}, \vec{r}'; [\rho]) = - \sum_{\alpha, \alpha'} \left(\omega_\alpha \star \frac{\partial^2 \Phi}{\partial n_\alpha n_{\alpha'}} \star \omega_{\alpha'}\right)(\vec{r})\\
    &= - \sum_{\alpha, \alpha'} \int \diff{\vec{r}''} \omega_\alpha(\vec{r} - \vec{r}'') \frac{\partial^2 \Phi}{\partial n_\alpha \partial n_{\alpha'}}(\vec{r}''; [\rho]) \omega_{\alpha'}(\vec{r}'' - \vec{r}'),
    \end{split}
\end{equation}
and they can be evaluated via nested forward-mode differentiation \cite{Rehner2023FeOsOpenSourceFramework}.

In practice \cite{Tutorial}, it may be useful to supply both forward- and reverse-mode differentiation rules for convolutions, which are omnipresent in fundamental measure theory and which are usually implemented in terms of Fourier transforms using the convolution theorem.
However, calls to external fast-Fourier-transform libraries need not be differentiated directly.
Instead, specifying the product rule $\delta (f \star g)(\vec{r}) / \delta \rho(\vec{r}') = (\delta f / \delta \rho(\vec{r}') \star g)(\vec{r}) + (f \star \delta g / \delta \rho(\vec{r}'))(\vec{r})$  by providing custom Jacobi-vector and vector-Jacobi products via the respective mechanisms of the utilized automatic differentiation library circumvents direct differentiation of Fourier-transform calls.
The approach is demonstrated in the supplemental programming tutorial \cite{Tutorial}.

\subsubsection{Generic automatic differentiation of analytical and neural functionals}
\label{sec:direct_correlation_functions_generic}

While the considerations in Sec.~\ref{sec:direct_correlation_functions_FMT} only apply to the class of fundamental measure functionals, \emph{generic} differentiation methods are desirable particularly from the viewpoint of neural functionals.
Modular use of both differentiation modes is thereby key.

When starting from $F_\rmexc[\rho]$, it is natural to evaluate $c_1(\vec{r}) = -\beta \delta F_\rmexc[\rho] / \delta \rho(\vec{r})$ via a single reverse-mode differentiation pass, as the output of $F_\rmexc[\rho]$ is a scalar value.
\citet{Stierle2024ClassicalDensityFunctional} utilize this technique for the evaluation of PC-SAFT functionals for predicting adsorption \cite{Teh2025ClassicalDensityFunctional} in metal-organic frameworks \cite{Thiele2025UnlockingHydrogensPotential,Thiele2026EfficientPredictionMulticomponent}.
\citet{Dijkman2025LearningNeuralFreeenergy} apply the approach to their free-energy-based neural functional, see also Ref.~\cite{Sammuller2024NeuralDensityFunctionals} for related schemes.
In Fig.~\ref{fig:rhos}, we exemplify the evaluation of $c_1(x; [\rho])$ via reverse-mode automatic differentiation of $F_\mathrm{exc}[\rho]$ as given by Eq.~\eqref{eq:Fexc_FMT} using the Percus integrand~\eqref{eq:Percus_Phi}; the result agrees with all other routes and with a neural functional representing $c_1(x; [\rho])$.

\begin{figure}[tb]
    \centering
    \includegraphics{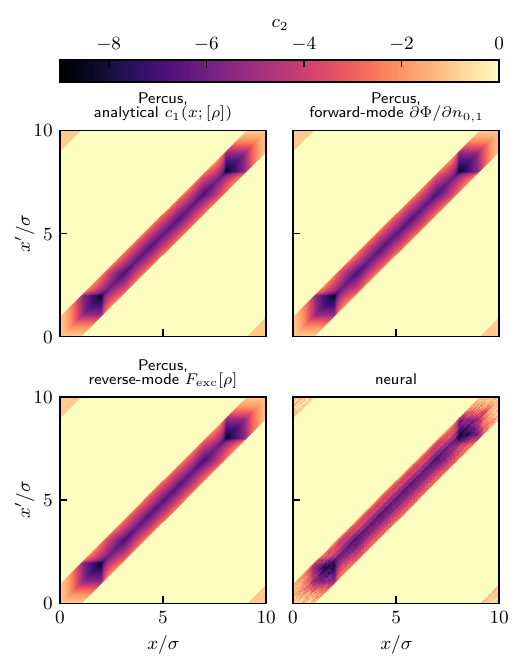}
    \caption{
    Two-body correlation functions $c_2(x, x')$ computed from forward-mode differentiation of $c_1(x; [\rho])$.
    We compare results using the same implementations of $c_1(x; [\rho])$ investigated in Fig.~\ref{fig:rhos}, as indicated by the labels above each panel; the inhomogeneous density profile $\rho(x)$ depicted in Fig.~\ref{fig:rhos} is reused here as functional input.
    The neural functional (lower right panel) reproduces closely the results obtained from several implementations of the exact Percus one-body direct correlation functional, which all agree with each other: fully analytical implementation (upper left panel), weighted density derivatives via forward-mode differentiation (upper right panel), and reverse-mode differentiation of $F_\mathrm{exc}[\rho]$ (lower left panel).
    The latter two routes invoke nested automatic differentiation (forward-over-forward and forward-over-reverse, respectively).
    }
    \label{fig:c2}
\end{figure}

Accessing the two-body direct correlation function on the basis of $F_\mathrm{exc}[\rho]$ can be facilitated by nested differentiation techniques.
Forward-over-reverse methods may be used to efficiently compute $c_2(\vec{r}, \vec{r}')$ for fixed $\vec{r}'$, or, due to the symmetry $c_2(\vec{r}, \vec{r}') = c_2(\vec{r}', \vec{r})$, for fixed $\vec{r}$.
The evaluation of the fully-resolved two-body direct correlation function $c_2(\vec{r}, \vec{r}')$ for all (discretized) positions of a spatial domain with $n$ grid points generally involves $n$ forward-over-reverse differentiation passes.
Corresponding results using Percus' excess free energy functional are depicted in Fig.~\ref{fig:c2}.
In general, however, it is important to consider whether the full two-body direct correlation function is required, or whether carrying out directional derivatives suffices (cf.\ Sec.~\ref{sec:OZ_Gateaux}).
Particularly for spatial dimension $d > 1$, the full evaluation of the $(2 d)$-dimensional quantity $c_2(\vec{r}, \vec{r}')$ becomes prohibitively expensive.
This is relevant e.g.\ when dealing with neural functionals in higher dimensions \cite{Glitsch2025NeuralDensityFunctional,Weimar2026CubicequivariantNeuralDensity,Cheng2026EquivariantLearningTransferable,Bui2026CharacterizingAdsorptionThermodynamics} but also for investigating direct correlation functions in binary hard sphere crystals via fundamental measure theory \cite{Simon2026DensityProfilesDirect}.

Based on a given functional form of $c_1(\vec{r}; [\rho])$, as is pertinent for the case of a locally learned neural functional \cite{Sammuller2023NeuralFunctionalTheory,Sammuller2024WhyNeuralFunctionals,Sammuller2024NeuralDensityFunctionals,Sammuller2025NeuralDensityFunctional}, similar considerations for the use of (nested) differentiation modes apply.
Straightforward application of either forward- or reverse-mode differentiation can yield access to the fully resolved two-body direct correlation function in inhomogeneous environments.
Results for $c_2(x, x')$ of the inhomogeneous hard rod fluid are shown in Fig.~\ref{fig:c2}, as obtained from analytical and neural density functionals.
In specific cases, full resolution is not required:
Fixing $\vec{r}$ turns the output to a single scalar value and hence suggests to use reverse-mode differentiation to evaluate $c_2(\vec{r}, \vec{r}') = \delta c_1(\vec{r}; [\rho]) / \delta \rho(\vec{r}')$ in a single pass.
In bulk fluids, due to translational invariance, this suffices to obtain the static structure factor and related pair correlation functions \cite{Sammuller2023NeuralFunctionalTheory,Sammuller2025NeuralDensityFunctional}.
This mechanism also underlies pair correlation regularization of neural functionals during training \cite{Dijkman2025LearningNeuralFreeenergy,Sammuller2024NeuralDensityFunctionals,Bui2025LearningClassicalDensity}.
Second-order differentiation of $c_1(\vec{r}; [\rho])$ yields the three-body direct correlation function $c_3(\vec{r}, \vec{r}', \vec{r}'') = \delta^2 c_1(\vec{r}; [\rho]) / (\delta \rho(\vec{r}') \delta \rho(\vec{r}''))$, as demonstrated based on a neural functional for the hard sphere fluid in bulk conditions \cite{Sammuller2023NeuralFunctionalTheory}.

Interoperability of forward and reverse mode, as provided by some (but not all) automatic differentiation frameworks, is highly useful for very flexible combinations of the above approaches.
For instance, given a fundamental measure functional, one can base the implementation of $c_1(\vec{r}; [\rho])$ either on the generically applicable reverse-mode differentiation of $F_\rmexc[\rho]$, or equivalently on forward-mode weighted density derivatives as laid out in Sec.~\ref{sec:direct_correlation_functions_FMT}, cf.\ Eq.~\eqref{eq:c1_FMT}.
In either case, it remains entirely possible to wrap both forward- and reverse-mode differentiation around the respective implementation of $c_1(\vec{r}; [\rho])$ for accessing higher-order correlation functions, as demonstrated in Fig.~\ref{fig:c2}.

\subsection{Gateaux derivatives in Ornstein-Zernike equations and sum rules}
\label{sec:OZ_Gateaux}

\subsubsection{Directional functional differentiation via Gateaux calculus}

As we lay out below, equations of Ornstein-Zernike type, such as Eq.~\eqref{eq:OZ}, as well as specific statistical mechanical sum rules feature naturally directional functional (Gateaux) derivatives.
For a generic functional $\mathcal{F}[\rho]$ (not to be confused with the free energy), the Gateaux derivative is defined as
\begin{equation}
    \label{eq:Gateaux}
    \mathcal{D}_\psi \mathcal{F}[\rho] = \left.\frac{\dd \mathcal{F}[\rho + \epsilon \psi]}{\dd \epsilon}\right|_{\epsilon = 0} = \int \diff{\vec{r}} \psi(\vec{r}) \frac{\delta \mathcal{F}[\rho]}{\delta \rho(\vec{r})},
\end{equation}
where $\psi(\vec{r})$ is a given (generic) one-body function.
As made explicit in Eq.~\eqref{eq:Gateaux}, the Gateaux calculus implements directional functional differentiation of $\mathcal{F}[\rho]$ for infinitesimal perturbations induced by $\psi(\vec{r})$; it can be viewed as a continuous version of the standard directional derivative and we have hence introduced the derivative operator~$\mathcal{D}_\psi$.

The fact that the single scalar $\epsilon$ parametrizes the functional perturbation in the first equality of Eq.~\eqref{eq:Gateaux} suggests to use forward-mode differentiation to evaluate expressions of this type.
In fact, despite the equivalence of both parametric derivative and integral form in Eq.~\eqref{eq:Gateaux}, pursuing the former route has crucial practical benefits.
To evaluate the integral form of Eq.~\eqref{eq:Gateaux}, cf.\ its second equality, one would need to collect $\delta \mathcal{F}[\rho] / \delta \rho(\vec{r})$ explicitly, preferably via reverse-mode differentiation, and to perform numerical integration across the spatial coordinate~$\vec{r}$.
In contrast, the parametric derivative $\dd \mathcal{F}[\rho + \epsilon \psi] / \dd \epsilon$ necessitates neither materialization of the full functional derivative $\delta \mathcal{F}[\rho] / \delta \rho(\vec{r})$ nor numerical integration over $\vec{r}$.
It is instead amenable to be evaluated along with the scalar value of $\mathcal{F}[\rho]$ in a single forward-mode differentiation pass.

The Gateaux approach is closely connected to the notion of Jacobian-vector products as introduced in Sec.~\ref{sec:automatic_differentiation}, whereby dealing with full Jacobians is avoided in a similar spirit.
Higher-order derivatives follow straightforwardly and they remain tractable in practice via nested forward-mode differentiation.
The second-order Gateaux derivative thereby generalizes (functional) vector-Hessian-vector products:
\begin{equation}
    \label{eq:Gateaux_second_order}
    \mathcal{D}_{\psi_1} \mathcal{D}_{\psi_2} \mathcal{F}[\rho] = \iint \diff{\vec{r}} \diff{\vec{r}'} \psi_1(\vec{r}) \psi_2(\vec{r}') \frac{\delta^2 \mathcal{F}[\rho]}{\delta \rho(\vec{r}) \delta \rho(\vec{r}')}.
\end{equation}

In the following, we identify the Gateaux structure in different types of Ornstein-Zernike equations as well as in fundamental sum rules arising from statistical mechanical invariance properties, and we lay out important consequences for numerical work.

\subsubsection{Inhomogeneous Ornstein-Zernike equation}

\begin{figure}[tb]
    \centering
    \includegraphics{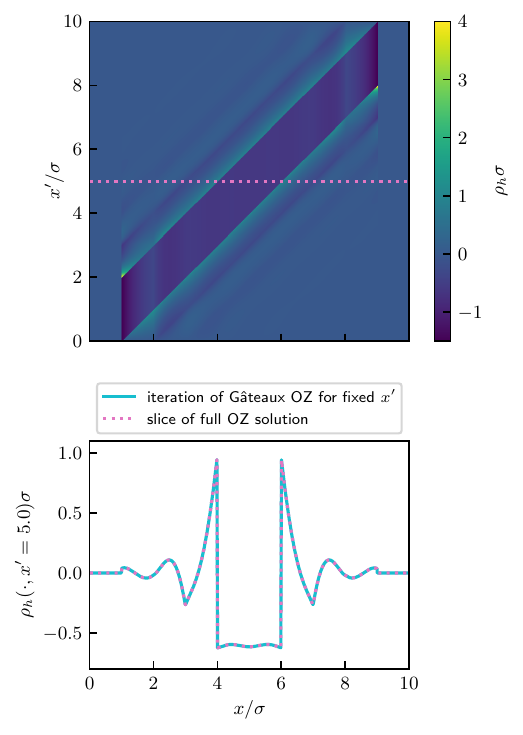}
    \caption{
    Upper panel: density-scaled total correlation function $\rho_h(x, x') = \rho(x) h(x, x')$ obtained from solution of the inhomogeneous Ornstein-Zernike equation~\eqref{eq:OZ}, whereby $c_2(x, x')$ is provided via automatic differentiation of the analytical Percus functional; cf.\ upper left panel of Fig.~\ref{fig:c2}.
    Lower panel: $\rho_h(x, x')$ for fixed second position argument $x' / \sigma = 5$ computed via Picard iteration of the Gateaux form~\eqref{eq:OZ_Gateaux} of the inhomogeneous Ornstein-Zernike equation (solid cyan line).
    The terms on the right-hand side of Eq.~\eqref{eq:OZ_Gateaux} are thereby evaluated via reverse- and forward-mode differentiation of $c_1(x; [\rho])$, respectively, without requiring full resolution of any two-body correlation function.
    Comparison with the former standard route (dotted pink line, corresponding to the slice indicated in the upper panel) confirms the viability of this approach.
    }
    \label{fig:OZ}
\end{figure}

Identifying the Gateaux derivative in the second term of the inhomogeneous Ornstein-Zernike equation \eqref{eq:OZ} yields the equivalent form
\begin{equation}
    \label{eq:OZ_Gateaux}
    h(\vec{r}, \vec{r}') = \frac{\delta c_1(\vec{r}'; [\rho])}{\delta \rho(\vec{r})} + \mathcal{D}_{\rho_h(\cdot, \vec{r}')} c_1(\vec{r}; [\rho]),
\end{equation}
where $\rho_h(\vec{r}, \vec{r}') = \rho(\vec{r}) h(\vec{r}, \vec{r}')$ and the dot denotes the free argument, i.e.\ $\rho_h(\cdot, \vec{r}')$ is a one-body function with fixed second argument $\vec{r}'$.
We have additionally utilized the relationship~\eqref{eq:c2_from_c1} of one- and two-body direct correlation functionals to treat the first term on the right-hand side of Eq.~\eqref{eq:OZ_Gateaux}; $\vec{r}$ and $\vec{r}'$ can be swapped due to symmetry.
The rewriting of both terms is instructive and highly relevant from the viewpoint of automatic differentiation of $c_1(\vec{r}; [\rho])$:
For fixed $\vec{r}'$, the first term in Eq.~\eqref{eq:OZ_Gateaux} can be resolved in a single reverse-mode differentiation pass (recall that the output of $c_1(\vec{r}'; [\rho])$ is scalar for given $\vec{r}'$).
The second term is efficiently accessible via forward-mode differentiation.
Thus providing the one-body function $\rho_h(\cdot, \vec{r}')$ for fixed $\vec{r}'$ suffices to carry out the directional derivative of $c_1(\vec{r}; [\rho])$ in a single forward pass.

Equation~\eqref{eq:OZ_Gateaux} hence facilitates a \emph{decoupling} of both arguments $\vec{r}$ and $\vec{r}'$:
$h(\vec{r}, \vec{r}')$ can be computed for fixed $\vec{r}'$ without ever needing to resolve pair correlation functions for all permissible $\vec{r}$ and $\vec{r}'$.
In contrast, the treatment of the standard Ornstein-Zernike equation~\eqref{eq:OZ} requires one to supply the fully resolved two-body direct correlation function $c_2(\vec{r}, \vec{r}')$ to evaluate the second (integral) term on its right-hand side; no such decoupling can be exploited in this case.
As two-body functions possess $2 d$ degrees of freedom in $d$ spatial dimensions, the reformulation via Eq.~\eqref{eq:OZ_Gateaux} is hence highly relevant.
In practice, $h(\vec{r}, \vec{r}')$ can be determined for each pertinent~$\vec{r}'$ via self-consistent iteration of Eq.~\eqref{eq:OZ_Gateaux}, e.g.\ using the Picard scheme analogous to Eq.~\eqref{eq:Picard}.
This approach is demonstrated in Fig.~\ref{fig:OZ} on the basis of Percus' analytical functional.
Self-consistent iteration of Eq.~\eqref{eq:OZ_Gateaux} yields $\rho_h(x, x')$ for fixed $x'$, which agrees with the solution of the standard Ornstein-Zernike equation~\eqref{eq:OZ} upon supplying the fully resolved function $c_2(x, x')$, as verified in Fig.~\ref{fig:OZ}.

Alternatively and equivalently to Eq.~\eqref{eq:OZ_Gateaux}, it is possible to treat the entire right-hand side of the inhomogeneous Ornstein-Zernike equation~\eqref{eq:OZ} in terms of a single Gateaux derivative:
\begin{equation}
    \label{eq:OZ_Gateaux_only}
    \begin{split}
    h(\vec{r}, \vec{r}') &= \int \diff{\vec{r}''} c_2(\vec{r}, \vec{r}'') \left[ \delta(\vec{r}'' - \vec{r}') + \rho(\vec{r}'') h(\vec{r}'', \vec{r}') \right]\\
    &= \mathcal{D}_{\rho^\delta_h(\cdot, \vec{r}')} c_1(\vec{r}; [\rho])
    \end{split}
\end{equation}
Here the directional functional differentiation is carried out along the one-body function $\rho^\delta_h(\cdot, \vec{r}') = \delta(\cdot - \vec{r}') + \rho(\cdot) h(\cdot, \vec{r}')$.
Analogously to Eq.~\eqref{eq:OZ_Gateaux}, Eq.~\eqref{eq:OZ_Gateaux_only} facilitates a decoupling of the position arguments $\vec{r}$ and $\vec{r}'$.
However, instead of the mixed reverse- and forward-mode approach appropriate for the right-hand side of Eq.~\eqref{eq:OZ_Gateaux}, the sole Gateaux derivative on the right-hand side of Eq.~\eqref{eq:OZ_Gateaux_only} can be evaluated using only forward-mode differentiation.
While the numerical treatment of the Dirac distribution can be subtle, Eq.~\eqref{eq:OZ_Gateaux_only} is hence useful in settings where reverse-mode differentiation is not available.

Considering the inhomogeneous Ornstein-Zernike equation in reduced geometries does not interfere with its inherent Gateaux structure.
Upon imposing planar symmetry and integrating out the translationally invariant $y$ and $z$ directions, Eq.~\eqref{eq:OZ} becomes
\begin{align}
    \label{eq:OZ_planar}
    h(x, x') &= c_2(x, x') + \int \diff{x''} c_2(x, x'') \rho(x'') h(x'', x')\\
    \label{eq:OZ_planar_Gateaux}
    &= \frac{\delta c_1(x'; [\rho])}{\delta \rho(x)} + \mathcal{D}_{\rho_h(\cdot, x')} c_1(x; [\rho]).
\end{align}
The treatment of the first and second term in Eq.~\eqref{eq:OZ_planar_Gateaux} via reverse- and forward-mode differentiation, respectively, hence remains applicable based on a given planar functional $c_1(x; [\rho])$.

In spherical geometry, where the density profile $\rho(r)$ depends only on the radial distance $r$ from the origin, the Ornstein-Zernike equation reduces to \cite{Kampa2026SphericalMetadensityFunctional}
\begin{align}
    \label{eq:OZ_spherical}
    \bar{h}(r, r') &= \bar{c}_2(r, r') + 4 \pi \int \diff{r''} r''^2 \bar{c}_2(r, r'') \rho(r'') \bar{h}(r'', r')\\
    \label{eq:OZ_spherical_Gateaux}
    &= \frac{1}{4 \pi r^2} \frac{\delta c_1(r'; [\rho])}{\delta \rho(r)} + \mathcal{D}_{\rho_{\bar{h}}(\cdot, r')} c_1(r; [\rho]).
\end{align}
The overbars denote spherical averaging \cite{Kampa2026SphericalMetadensityFunctional} and we have introduced $\rho_{\bar{h}}(r, r') = \rho(r) \bar{h}(r, r')$.
Up to geometrical normalization factors, Eq.~\eqref{eq:OZ_spherical_Gateaux} carries the same Gateaux form as the fully inhomogeneous version~\eqref{eq:OZ_Gateaux}, such that analogous numerical treatment remains feasible based on a spherically reduced functional $c_1(r; [\rho])$.

\subsubsection{One-body Ornstein-Zernike equations in hyper- and metadensity functional theory}

Integral equations of similar Ornstein-Zernike type arise both in hyperdensity \cite{Sammuller2024HyperdensityFunctionalTheory,Sammuller2025WhyHyperdensityFunctionals,Sammuller2026MultivariateHyperdensityFunctional,Bui2025FirstprinciplesApproachElectromechanics,Bui2026DielectrocapillarityExquisiteControl} and metadensity \cite{Kampa2025MetadensityFunctionalTheory,Kampa2026MetadensityFunctionalLearning,Kampa2026SphericalMetadensityFunctional} functional theory, and we lay out pertinent reformulations in terms of Gateaux derivatives in the following.

Hyperdensity functional theory provides a framework for the prediction of complex order parameters, as defined by (virtually) arbitrary phase space functions $\hat{A}(\vec{r}^N)$ \cite{Sammuller2024HyperdensityFunctionalTheory,Sammuller2025WhyHyperdensityFunctionals}.
The hyper-Ornstein-Zernike equation
\begin{equation}
    \label{eq:hyper-OZ}
    c_A(\vec{r}) = \frac{\chi_A(\vec{r})}{\rho(\vec{r})} - \int \diff{\vec{r}'} c_2(\vec{r}, \vec{r}') \chi_A(\vec{r}')
\end{equation}
thereby constitutes a central relation between the hyperdirect correlation functional $c_A(\vec{r}; [\rho])$ and the hyperfluctuation profile $\chi_A(\vec{r}) = \cov(\hat{\rho}(\vec{r}), \hat{A})$, whereby $\cov(\cdot, \cdot)$ denotes the covariance.
Upon identifying the second term as a Gateaux derivative, Eq.~\eqref{eq:hyper-OZ} assumes the following equivalent form:
\begin{equation}
    \label{eq:hyper-OZ_Gateaux}
     c_A(\vec{r}) = \frac{\chi_A(\vec{r})}{\rho(\vec{r})} - \mathcal{D}_{\chi_A} c_1(\vec{r}; [\rho]),
\end{equation}
which is beneficial in numerical work as the explicit computation of $c_2(\vec{r}, \vec{r}')$ is circumvented.

The fluctuation Ornstein-Zernike equation \cite{Eckert2020FluctuationProfilesInhomogeneous,Eckert2023LocalMeasuresFluctuations}
\begin{equation}
    \label{eq:fluctuation-OZ}
    \frac{\chi_\mu(\vec{r})}{\rho(\vec{r})} = \beta + \int \diff{\vec{r}'} c_2(\vec{r}, \vec{r}') \chi_\mu(\vec{r}')
\end{equation}
arises as special case of the hyper-Ornstein-Zernike equation~\eqref{eq:hyper-OZ} when choosing $\hat{A} = N$, in which case $\chi_\mu(\vec{r}) = \beta \chi_A(\vec{r})$ and $c_A(\vec{r}; [\rho]) = 1$.
Its corresponding Gateaux derivative form is
\begin{equation}
    \label{eq:fluctuation-OZ_Gateaux}
    \frac{\chi_\mu(\vec{r})}{\rho(\vec{r})} = \beta + \mathcal{D}_{\chi_\mu} c_1(\vec{r}; [\rho]).
\end{equation}

A recent generalization of the hyperdensity functional framework facilitates the simultaneous treatment of multiple variables and their higher-order correlation functions \cite{Sammuller2026MultivariateHyperdensityFunctional}.
In order to determine the second-order hyperdirect correlation functional $c^A_{1,\ell\ell'}(\vec{r}; [\rho])$ corresponding to two phase space functions $\hat{A}_\ell$ and $\hat{A}_{\ell'}$, the following second-order hyper-Ornstein-Zernike equation
\begin{equation}
    \label{eq:multi-hyper-OZ_Gateaux}
    \begin{split}
    c^A_{1,\ell\ell'}(\vec{r}) &= \frac{\chi_{\ell\ell'}(\vec{r})}{\rho(\vec{r})} - \frac{\chi_\ell(\vec{r}) \chi_{\ell'}(\vec{r})}{\rho(\vec{r})^2}\\
    &\quad- \mathcal{D}_{\chi_{\ell'}} c^A_{1,\ell}(\vec{r}; [\rho]) - \mathcal{D}_{\chi_{\ell}} c^A_{1,\ell'}(\vec{r}; [\rho])\\
    &\quad- \mathcal{D}_{\chi_{\ell}} \mathcal{D}_{\chi_{\ell'}} c_1(\vec{r}; [\rho]) - \mathcal{D}_{\chi_{\ell\ell'}} c_1(\vec{r}; [\rho])
    \end{split}
\end{equation}
constitutes a central numerical device in the data-driven machine-learning of all required functionals.
The Gateaux derivatives in Eq.~\eqref{eq:multi-hyper-OZ_Gateaux} are thereby essential for making the evaluation of its right-hand side computationally feasible \cite{Sammuller2026MultivariateHyperdensityFunctional}.

Metadensity functional theory concerns the incorporation of the interparticle interaction potential into pertinent functional relationships.
In particular, for pairwise interacting fluids, the one-body direct correlation functional $c_1(\vec{r}; [\rho, \beta\phi])$ attains explicit dependence on the thermally scaled pair potential $\beta \phi(r)$.
The meta-Ornstein-Zernike equation \cite{Kampa2025MetadensityFunctionalTheory}
\begin{equation}
    \label{eq:meta-OZ}
    c_\phi(\vec{r}, r') = \frac{\chi_\phi(\vec{r}, r')}{\rho(\vec{r})} - \int \diff{\vec{r}''} c_2(\vec{r}, \vec{r}'') \chi_\phi(\vec{r}'', r')
\end{equation}
relates the metadirect correlation functional $c_\phi(\vec{r}, r'; [\rho, \beta \phi]) = \delta c_1(\vec{r}; [\rho, \beta \phi]) / \delta \beta \phi(r')$ to the metafluctuation profile $\chi_\phi(\vec{r}, r') = \delta \rho(\vec{r}) / \delta \beta \phi(r')$.
The integral term in Eq.~\eqref{eq:meta-OZ} possesses again the required form for reformulation in terms of a Gateaux derivative:
\begin{equation}
    \label{eq:meta-OZ_Gateaux}
    c_\phi(\vec{r}, r') = \frac{\chi_\phi(\vec{r}, r')}{\rho(\vec{r})} - \mathcal{D}_{\chi_\phi(\cdot, r')} c_1(\vec{r}; [\rho, \beta \phi]),
\end{equation}
whereby the derivative operator is understood to act only on the density argument while the functional argument $\beta \phi$ remains fixed.
For fixed $r'$, forward-mode differentiation of a given metadensity functional $c_1(\vec{r}; [\rho, \beta \phi])$ is suitable to yield both $c_\phi(\vec{r}, r') = \delta c_1(\vec{r}; [\rho, \beta \phi]) / \delta \beta \phi(r')$ and $\mathcal{D}_{\chi_\phi(\cdot, r')} c_1(\vec{r}; [\rho, \beta \phi])$.

\subsubsection{Sum rules}

The integral structure common to the different types of Ornstein-Zernike equations laid out above also re-emerges in a class of fundamental statistical mechanical sum rules, which are expounded in the following.
These arise as a consequence of applying gauge invariance \cite{Muller2024GaugeInvarianceEquilibriuma} and Noether's theorem \cite{Hermann2021NoethersTheoremStatistical} to the classical statistical mechanical phase space, and they can hence be viewed as fundamental constraints that any physically sensible density functional representation needs to satisfy.

Global translational invariance of the internal interaction potential $u(\vec{r}^N)$ implies that the total internal force density $\vec{F}_\rmint^\circ = - \langle \sum_i \nabla_i u(\vec{r}^N) \rangle$ vanishes \cite{Hermann2021NoethersTheoremStatistical}, whereby $\nabla_i$ acts on the coordinate $\vec{r}_i$.
From a density functional viewpoint, integration of the local internal force density $\vec{F}_\rmint(\vec{r}) = \kB T \rho(\vec{r}) \nabla c_1(\vec{r}; [\rho])$ over the entire system yields
\begin{equation}
\begin{split}
    0 &= \vec{F}_\rmint^\circ = - \int \diff{\vec{r}} \rho(\vec{r}) \nabla \frac{\delta F_\rmexc[\rho]}{\delta \rho(\vec{r})}\\
    &= \int \diff{\vec{r}} (\nabla \rho(\vec{r})) \frac{\delta F_\rmexc[\rho]}{\delta \rho(\vec{r})},
\end{split}
\end{equation}
whereby partial integration leads to the last equality; we assume that boundary terms vanish \cite{Hermann2021NoethersTheoremStatistical}.
Comparison to the Gateaux derivative definition~\eqref{eq:Gateaux} thus reveals
\begin{equation}
    0 = \mathcal{D}_{\nabla \rho} F_\rmexc[\rho].
\end{equation}
That the directional derivative of $F_\rmexc[\rho]$ with respect to variations along the density gradient $\nabla \rho(\vec{r})$ indeed vanishes can be tested efficiently via forward-mode differentiation of a given excess free energy functional.

We further recall that local translational invariance generates the sum rule \cite{Hermann2021NoethersTheoremStatistical}
\begin{equation}
    \label{eq:sum_rule_translation}
    \nabla c_1(\vec{r}) = \int \diff{\vec{r}'} c_2(\vec{r}, \vec{r}') \nabla' \rho(\vec{r}'),
\end{equation}
where $\nabla'$ denotes the derivative with respect to $\vec{r}'$.
Equation~\eqref{eq:sum_rule_translation} connects the one-body and two-body direct correlation functionals in a nontrivial way, serving as an important consistency check for neural functionals \cite{Sammuller2023NeuralFunctionalTheory,Sammuller2024WhyNeuralFunctionals}.
Re-expressing Eq.~\eqref{eq:sum_rule_translation} via the Gateaux calculus yields
\begin{equation}
    \label{eq:sum_rule_translation_Gateaux}
    \nabla c_1(\vec{r}) = \mathcal{D}_{\nabla \rho} c_1(\vec{r}; [\rho]),
\end{equation}
which makes explicit the connection to the directional derivative of $c_1(\vec{r}; [\rho])$ along the density gradient $\nabla \rho(\vec{r})$.
One should be aware that the spatial derivatives, as induced by $\nabla$, are not directly amenable to automatic differentiation, as all quantities are usually represented numerically on a discretized grid.
Finite differencing schemes may be utilized instead.

Functional differentiation of Eq.~\eqref{eq:sum_rule_translation} with respect to $\rho(\vec{r}')$ yields the second-order sum rule \cite{Hermann2021NoethersTheoremStatistical}, which we express in Gateaux derivative form as follows:
\begin{equation}
    \label{eq:sum_rule_second_order_Gateaux}
    \nabla c_2(\vec{r}, \vec{r}') + \nabla' c_2(\vec{r}, \vec{r}') = \mathcal{D}_{\nabla \rho} c_2(\vec{r}, \vec{r}'; [\rho]),
\end{equation}
Equation~\eqref{eq:sum_rule_second_order_Gateaux} thus forms a constraint for the two-body direct correlation functional $c_2(\vec{r}, \vec{r}'; [\rho])$, with the directional functional derivative on the right-hand side evading the explicit and virtually intractable calculation of the fully-resolved inhomogeneous three-body direct correlation function $c_3(\vec{r}, \vec{r}', \vec{r}'')$.

\subsection{Implicit differentiation techniques}
\label{sec:implicit_differentiation}

In the preceding sections, automatic differentiation has been applied directly to \emph{explicitly} defined entities, most commonly density functionals represented either analytically or in terms of a neural network.
In the following, we show that the differentiation of implicitly defined mappings arises naturally in classical density functional theory, thus benefiting from the incorporation of automatic differentiation techniques.
Specifically, the central Euler-Lagrange equation~\eqref{eq:Euler-Lagrange} constitutes a fixed-point condition defining the implicit mapping $(V_\rmext(\vec{r}), \mu, T) \to \rho(\vec{r})$ from the control parameters to the equilibrium density profile.
Derivatives of the density profile with respect to these control parameters are in turn closely related to physically relevant quantities, as we lay out below, which motivates their efficient treatment via automatic differentiation.

\begin{figure}[tb]
    \centering
    \includegraphics{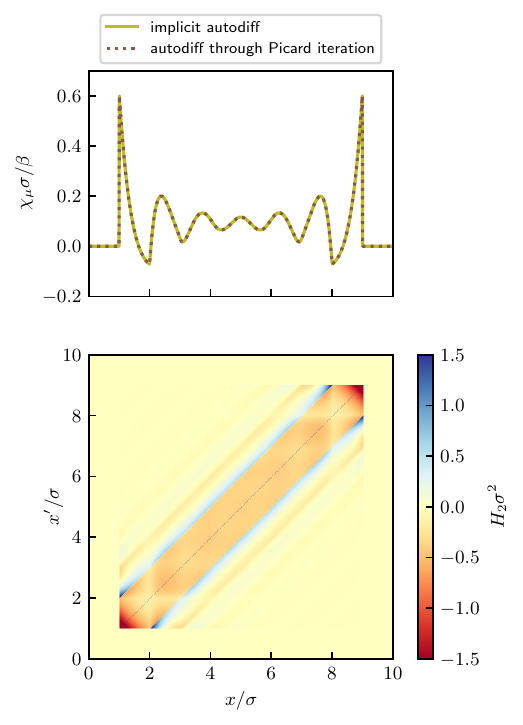}
    \caption{
    Upper panel: local compressibility $\chi_\mu(x)$ obtained via implicit automatic differentiation of the Euler-Lagrange equation with respect to the chemical potential (solid olive line), cf.\ Eq.~\eqref{eq:implicit_differentiation_chi_mu}.
    The result agrees with explicit automatic differentiation through the Picard iteration~\eqref{eq:Picard} (dotted brown line).
    Lower panel: Density-density correlation function $H_2(x, x')$ from implicit automatic differentiation with respect to the external potential, cf.\ Eq.~\eqref{eq:implicit_differentiation_H2}.
    The thermodynamic conditions and inhomogeneous environment investigated in both panels corresponds to the setup in Fig.~\ref{fig:rhos}; all shown results are acquired on the basis of the analytical Percus functional.
    The Julia library ImplicitDifferentiation.jl \cite{ImplicitDifferentiation.jl} has been used for the implementation of implicit automatic differentiation routines.
    }
    \label{fig:implicit}
\end{figure}

An ad hoc approach to compute derivatives of $\rho(\vec{r})$ is to apply automatic differentiation directly in the numerical solution of the Euler-Lagrange equation~\eqref{eq:Euler-Lagrange}.
For instance, it is entirely possible to differentiate \emph{through} the Picard iteration scheme~\eqref{eq:Picard}, as illustrated in Fig.~\ref{fig:implicit}.
However, doing so is rarely advisable, as the differentiation of many iteration steps can come with significant computational overhead, particularly for the case of reverse-mode differentiation, where all intermediate iteration results need to be stored in anticipation of the reverse pass.
As a much more effective approach, the fixed-point condition itself,
\begin{equation}
    \label{eq:implicit_differentiation_fixed_point}
    \rho(\vec{r}) = R(\vec{r}; [\rho, V_\rmext], \mu, T),
\end{equation}
suggests re-expressing derivatives of $\rho(\vec{r})$ via derivatives of $R(\vec{r}; [\rho, V_\rmext], \mu, T)$, which can in turn be determined automatically; we recall that $R(\vec{r}; [\rho, V_\rmext], \mu, T)$ denotes the right-hand side of the Euler-Lagrange equation~\eqref{eq:Euler-Lagrange}.
Implicit automatic differentiation hence decouples the numerical solution of the fixed-point problem from the evaluation of derivatives.
All that is required for the calculation of the latter is to supply a concrete form for the right-hand side of the fixed-point condition~\eqref{eq:implicit_differentiation_fixed_point}.
Further background on implicit differentiation techniques can be found in Refs.~\cite{Bell2008AlgorithmicDifferentiationImplicit,Margossian2022EfficientAutomaticDifferentiation,Blondel2022EfficientModularImplicit}.

We initially consider differentiation with respect to the chemical potential $\mu$, which yields
\begin{equation}
    \label{eq:implicit_differentiation_Euler-Lagrange}
    \begin{split}
    \frac{\partial \rho(\vec{r})}{\partial \mu} &= \frac{\partial R(\vec{r}; [\rho, V_\rmext], \mu, T)}{\partial \mu}\\
    &\quad+ \int \diff{\vec{r}'} \frac{\delta R(\vec{r}; [\rho, V_\rmext], \mu, T)}{\delta \rho(\vec{r'})} \frac{\partial \rho(\vec{r'})}{\partial \mu}
    \end{split}
\end{equation}
upon using the chain rule of (functional) differentiation.
Carrying out the derivatives of $R(\vec{r}; [\rho, V_\rmext], \mu, T)$ analytically and identifying the local compressibility $\chi_\mu(\vec{r}) = \partial \rho(\vec{r}) / \partial \mu$ leads, after rearrangement, precisely to the fluctuation Ornstein-Zernike equation~\eqref{eq:fluctuation-OZ}.
We proceed differently here and consider instead the fully automatic determination of derivatives of $R(\vec{r}; [\rho, V_\rmext], \mu, T)$.
Rearrangement of Eq.~\eqref{eq:implicit_differentiation_Euler-Lagrange} to
\begin{equation}
    \label{eq:implicit_differentiation_chi_mu}
    \begin{split}
    &\int \diff{\vec{r}'} \left[ \delta(\vec{r} - \vec{r}') - \frac{\delta R(\vec{r}; [\rho, V_\rmext], \mu, T)}{\delta \rho(\vec{r'})} \right] \chi_\mu(\vec{r}')\\
    &\quad= \frac{\partial R(\vec{r}; [\rho, V_\rmext], \mu, T)}{\partial \mu}
    \end{split}
\end{equation}
elucidates that $\chi_\mu(\vec{r})$ can be obtained as the solution of a linear system, whereby the chemical potential derivative of $R(\vec{r}; [\rho, V_\rmext], \mu, T)$ constitutes the inhomogeneity and $\int \diff{\vec{r}'} \left[ \delta(\vec{r} - \vec{r}') - \delta R(\vec{r}; [\rho, V_\rmext], \mu, T) / \delta \rho(\vec{r'}) \right]$ is the linear operator (``matrix'').
While the numerical solution of such linear systems is possible with generic methods, matrix-free schemes are particularly desirable for this task \cite{Blondel2022EfficientModularImplicit}, as these avoid the explicit calculation of the full functional derivative $\delta R(\vec{r}; [\rho, V_\rmext], \mu, T) / \delta \rho(\vec{r'})$.
In Fig.~\ref{fig:implicit}, we show $\chi_\mu(x)$ for the considered hard rod fluid under confinement obtained via the above implicit differentiation approach.
The result agrees with explicit differentiation through the Picard iteration scheme~\eqref{eq:Picard}.

Thermodynamic derivatives of the density profile via implicit differentiation such as in Eq.~\eqref{eq:implicit_differentiation_chi_mu} are also considered within FeOs \cite{Rehner2023FeOsOpenSourceFramework}.
Performing the corresponding temperature derivative analogous to Eq.~\eqref{eq:implicit_differentiation_chi_mu} yields the local thermal susceptibility $\chi_T(\vec{r}) = \partial \rho(\vec{r}) / \partial T$, which satisfies again an associated Ornstein-Zernike equation \cite{Eckert2020FluctuationProfilesInhomogeneous,Eckert2023LocalMeasuresFluctuations}.

It is furthermore instructive to consider the accessibility of total correlation functions based on implicit differentiation.
Recalling the identity $H_2(\vec{r}, \vec{r}') = -\delta \rho(\vec{r}) / \delta \beta V_\rmext(\vec{r}')$, functional differentiation of the Euler-Lagrange equation with respect to $V_\rmext(\vec{r}')$ yields
\begin{equation}
    \label{eq:implicit_differentiation_H2}
    \begin{split}
    &\int \diff{\vec{r}''} \left[ \delta(\vec{r} - \vec{r}'') - \frac{\delta R(\vec{r}; [\rho, V_\rmext], \mu, T)}{\delta \rho(\vec{r''})} \right] H_2(\vec{r}'', \vec{r}')\\
    &\quad= - \frac{\delta R(\vec{r}; [\rho, V_\rmext], \mu, T)}{\delta \beta V_\rmext(\vec{r}')}.
    \end{split}
\end{equation}
Equation~\eqref{eq:implicit_differentiation_H2} is equivalent to the inhomogeneous Ornstein-Zernike equation~\eqref{eq:OZ}.
However, instead of performing the remaining derivatives by analytical means, these can be treated automatically, allowing for simple calculation of total correlation functions upon supplying merely the Euler-Lagrange fixed-point condition~\eqref{eq:Euler-Lagrange}.
The result for the density-density correlation function $H_2(x, x')$ of the inhomogeneous hard rod fluid obtained via this route is shown in Fig.~\ref{fig:implicit}.

Another important case for implicit differentiation arises when self-consistency of the density profile shall be utilized in the training of machine-learned functionals.
Here the task is to differentiate via reverse mode through a loss function, which may now contain the iterative solution of the Euler-Lagrange equation~\eqref{eq:Euler-Lagrange} as an intermediate computational step.
The solution thereby depends in general on the trainable parameters $\Theta$ of the neural functional, which are to be optimized and which hence enter the right-hand side of the fixed-point condition~\eqref{eq:implicit_differentiation_fixed_point}: $R(\vec{r}; [\rho, V_\rmext], \mu, T, \Theta)$.
In this case, implicit automatic differentiation provides a means to perform the reverse-mode differentiation pass efficiently.
\citet{Simon2024MachineLearningDensity} use a similar approach for training their orientationally resolved neural density functional.

\section{Conclusions}
\label{sec:conclusions}

In conclusion, we have described how automatic differentiation can shed new light on the efficient numerical implementation and utilization of classical density functionals.
As we have demonstrated, classical density functional theory gives rise to a formal, yet readily usable computational framework, which can be complemented naturally by the simultaneous application of multiple automatic differentiation techniques.
The distinction of forward- and reverse-mode differentiation is crucial particularly when working with density functionals, as these constitute high-dimensional mappings in numerical settings.
Targeted utilization and combination of both methods is central for conceptualizing flexible and generically applicable workflows.
Automatic differentiation hence allows one to fully engage with the variational calculus that underlies the theory, which is key to developing viable computational schemes for predicting the correlated behavior of soft matter.

We have laid out several approaches for the calculation of (higher-order) direct correlation functions.
Following Ref.~\cite{Rehner2023FeOsOpenSourceFramework}, analytical functionals based on fundamental measure theory serve as an initial platform for the utilization of forward-mode differentiation, which facilitates the treatment of weighted density derivatives generated via functional differentiation of the fundamental measure excess free energy functional $F^\rmFMT_\rmexc[\rho]$, cf.\ Eqs.~\eqref{eq:Fexc_FMT}, \eqref{eq:c1_FMT}, and \eqref{eq:c2_FMT}.
For general excess free energy functionals $F_\rmexc[\rho]$, reverse-mode differentiation yields immediate access to the one-body direct correlation function $c_1(\vec{r})$.
When working on the basis of neural functionals \cite{Sammuller2023NeuralFunctionalTheory,Sammuller2024WhyNeuralFunctionals,Sammuller2025NeuralDensityFunctional} representing $c_1(\vec{r}; [\rho])$, $F_\rmext[\rho]$ remains accessible via functional line integration, while automatic differentiation yields the two-body direct correlation function $c_2(\vec{r}, \vec{r}')$ via several routes.
As we have demonstrated, modular use of both differentiation modes can be decisive particularly for accessing higher-order correlation functions.

The inhomogeneous Ornstein-Zernike equation~\eqref{eq:OZ} as well as integral equations with similar formal structure allow bespoke treatment via Gateaux derivatives, which implements directional functional differentiation.
We have laid out reformulations of different types of Ornstein-Zernike equations as well as statistical mechanical sum rules in terms of Gateaux derivatives; these accommodate efficient numerical treatment via forward-mode automatic differentiation.
The reformulation is highly relevant in practical applications: explicit evaluation of full functional derivatives and numerical integration is entirely avoided, and the Gateaux form~\eqref{eq:OZ_Gateaux} of the inhomogeneous Ornstein-Zernike equation decouples both position arguments of all two-body correlation functions, thus enabling an effective one-body treatment.

The central Euler-Lagrange equation~\eqref{eq:Euler-Lagrange} constitutes an implicit (fixed-point) condition for the equilibrium density profile and it is hence amenable to implicit automatic differentiation schemes.
We have laid out the general mechanism of implicit differentiation along with concrete examples for determining the local compressibility and the total (density-density) correlation function.
The merit is again both conceptual as well as practical: only the fixed-point condition needs to be supplied in a differentiable form; its numerical solution scheme, e.g.\ Picard iteration according to Eq.~\eqref{eq:Picard}, is not invoked in the automatic calculation of derivatives.

While the classical density functional formalism is particularly suitable for the inclusion of automatic differentiation, we see much relevance in its generic utilization in related disciplines.
Power functional theory \cite{Schmidt2022PowerFunctionalTheory} provides a pertinent extension to nonequilibrium systems: analyzing the causal (functional) kinematic map from density and velocity profiles to internal forces via automatic differentiation could for instance be useful for the extraction of memory kernels.
In more general statistical mechanical contexts, differentiable many-body simulations are an effective means for the targeted (inverse) design of reaction pathways and self-assembly \cite{Goodrich2021DesigningSelfassemblingKinetics,Blondel2022EfficientModularImplicit,Krueger2024TuningColloidalReactions}.
Differentiating through particle trajectories also underlies the determination of recently explored out-of-equilibrium correlation functions arising from dynamical gauge invariance \cite{Muller2025DynamicalGaugeInvariance}, further elucidating the general relevance of automatic differentiation techniques across several disciplines in statistical mechanics.

\section*{Data availability}

The data that support the findings of this article are openly available in the form of a programming tutorial~\cite{Tutorial}.

\begin{acknowledgments}
I thank Frederic Bender and Matthias Schmidt for useful discussions.
This work is supported by the DFG (Deutsche Forschungsgemeinschaft) under Project No.\ 551294732.
This project is funded by the Bavarian State Ministry of Science and the Arts in the framework of the bidt Graduate Center for Postdocs.
\end{acknowledgments}

\bibliography{references}

\end{document}